\documentclass{article}

\usepackage{PRIMEarxiv}

\usepackage[utf8]{inputenc} 
\usepackage[T1]{fontenc}    
\usepackage{amsmath}
\usepackage{amsfonts}       
\usepackage{url}            
\usepackage{booktabs}       
\usepackage{nicefrac}       
\usepackage{microtype}      
\usepackage{fancyhdr}       
\usepackage{graphicx}       
\usepackage{enumerate}
\usepackage{ragged2e}
\usepackage{rotating}
\usepackage{siunitx}
\usepackage[round,authoryear,sort&compress]{natbib}
\usepackage[hidelinks]{hyperref}       

\providecommand{\doi}[1]{\href{https://doi.org/#1}{\nolinkurl{#1}}}

\title{A simple neighborhood baseline is hard to beat: leakage-safe, patient-held-out evaluation of masked-gene prediction in spatial transcriptomics}

\author{
  Sadia Ruhama\thanks{Corresponding author.} \\
  Department of Computer Science and Engineering\\ BRAC University \\
  \texttt{sadia.ruhama@g.bracu.ac.bd} \\
}

\begin{document}
\maketitle

\begin{abstract}
Predicting unmeasured genes from measured ones is common in spatial transcriptomics, and neighbor-conditioned models are reported to benefit from spatial context. Such reports are hard to interpret when targets remain visible in neighboring spots, data are split by spot, and simple baselines are absent. We evaluated masked-gene prediction on Visium data from clear-cell renal cell carcinoma (two 12-case cohorts and an independent eight-donor study) and prostate cancer (44 patients), hiding targets in every spot, holding out whole patients, and pre-specifying decision rules. The largest shortcuts changed results by several times the true spatial effect: splitting by spot lowered error by 8--10\%, and running our implementation of a prior multiview model under a within-sample protocol (with fewer trees) made it 14\% more accurate, from worse than our baseline to 6--9\% better. Without leakage, ridge regression on neighbor averages lowered root-mean-square error over a spot-only model by about 1.5\% on average in kidney cancer, improving every held-out case, and by 1.1\% in prostate cancer. In kidney cancer, it outperformed graph neural networks and three existing models. The gain required real neighbors; 124 of 166 testable genes improved significantly (FDR 10\%) and none worsened significantly. The gain held across normalizations and after depth residualization, although a depth-covariate test was not significant in one cohort. Only $\sim$15\% of within-section variance was reproducible at half depth. Spatial imputation methods should be tested on held-out patients with targets hidden everywhere; for cohorts of this size, a simple linear model is a sufficient default.
\end{abstract}


\section{Introduction}\label{sec:intro}

Spatial transcriptomics measures gene expression in place, but every platform trades coverage against resolution and cost. Sequencing-based arrays such as Visium capture the whole transcriptome in spots 55~$\mu$m across, yet most genes are detected sparsely in any one spot, while targeted imaging panels measure only a few hundred genes. Predicting genes that were not measured, or were measured too sparsely to use, from the genes that were is therefore a recurring task. It is used to complete dropout entries, to extend targeted panels and to pretrain spatial foundation models through a masked-gene objective \citep{Li2022bench,Ruiz2025,Zhan2026}.

Spatial models are expected to help with this task because tissue is organized. Neighboring spots share cell types and microenvironments, so a spot's neighbors should carry information about its unmeasured genes beyond what its own measured genes provide. Recent models exploit this with transformers over a spot's neighborhood \citep[SpaCKLE;][]{Mejia2024,Ruiz2025}, graph networks pretrained to reconstruct masked genes from neighboring spots \citep[SAGE-FM;][]{Zhan2026} and multiview models that separate a spot's own expression from that of its surroundings \citep[MISTy;][]{Tanevski2022}.

What the reported gains of such models mean depends on how they are evaluated. Under common protocols the masked gene of a spot often remains visible in its neighbors, gene selection or normalization may use all sections, data are split by spot, section or slide rather than by patient, and simple baselines are weak or missing. These are instances of well-known leakage patterns in machine learning for biology \citep{Kaufman2012,Whalen2022,Kapoor2023}. A second difficulty is scale: Visium counts are noisy, so even a perfect model explains only part of the held-out variance, and a small gain is hard to judge without knowing what is attainable.

\begin{figure}[tbp]
\centering\includegraphics[width=\linewidth]{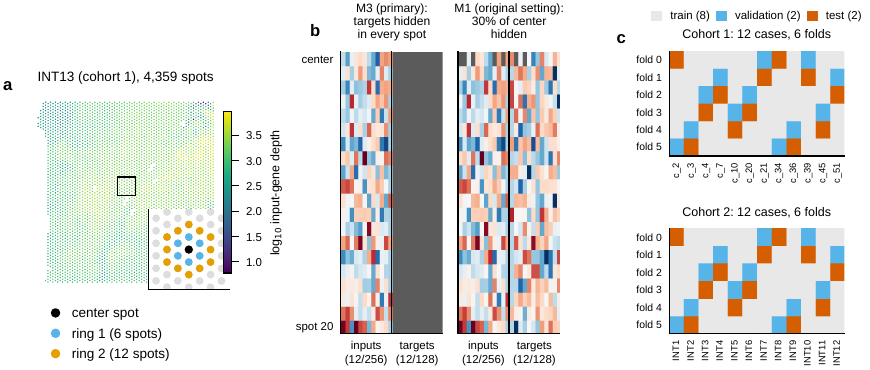}
\caption{Task, masking schemes and patient-held-out protocol. (a) One cohort-1 Visium section (INT13, 4359 spots) colored by log$_{10}$ input-gene depth; the inset shows one center spot, its first ring of six neighbors (about 100~$\mu$m) and its second ring of twelve (170--200~$\mu$m) from the frozen spatial graph. (b) Real expression for 20 spots and 24 genes (12 inputs, 12 targets). Under M3, the primary scheme, target genes are hidden in every spot; under M1, close to the existing models' setting, 30\% of the center spot's genes are hidden and neighbors stay visible. (c) Assignment of the 12 cases of each ccRCC cohort to training, validation and test sets in six folds; every case is tested once. Cohort-1 cases carry the identifiers of the original study (c\_2 to c\_51), which Supplementary Table~S3 maps to INT13--INT24.}
\label{fig:setup}
\end{figure}

We therefore ask a focused question under a protocol that closes these routes. When the target genes are hidden in every spot and whole patients are held out, how much does spatial context add to predicting held-out genes, and do neighbor-conditioned neural models capture more of it than a closed-form linear model? We study 24 Visium sections of clear-cell renal cell carcinoma (ccRCC) from HEST-1k \citep{Jaume2024}, analyzed as an exploratory cohort and a confirmatory replication, an independent ccRCC study \citep{Li2022ccrcc} and 44 prostate cancer patients \citep{Kiviaho2024} (Fig.~\ref{fig:setup}). Decision rules for each primary analysis were written before it was run on real data, and we report them as they fell.

Our contributions are:
\begin{enumerate}[(i)]
\item \textbf{Leakage, measured.} We quantify how much each common evaluation shortcut changes the reported error of the same models. Splitting by spot and using the test section's own target statistics each inflate accuracy by several times the true spatial effect and distort model comparisons; making neighbors' targets visible reverses the ranking. Our implementation of a prior multiview model, run under its own within-sample protocol, moves from worse than our baseline to better than it with the same features and targets and fewer trees.
\item \textbf{A small, replicated spatial gain.} Under patient-held-out, target-hidden evaluation, a ridge regression given neighbor averages improves on a spot's own genes by about 1.5\% root-mean-square error (RMSE) on average, with improvement in every held-out ccRCC case (0.6--3.9\%). The gain requires real neighbors, is not explained by slide-level profiles, normalization or panel size, and transfers to an independent study and to prostate cancer. It is spread over many genes.
\item \textbf{A strong, cheap baseline.} Graph neural networks trained from scratch and three existing neighbor-conditioned models, one of them also as a pretrained checkpoint, are all less accurate than closed-form 2-hop ridge regression, including when given matched preprocessing. For spot-level data from cohorts of this size, a linear model is therefore a sufficient default.
\item \textbf{A noise-ceiling reading of small gains.} Using binomial count thinning, we show that only about 15\% of within-section variation is reproducible at half depth, that most of what models achieve tracks sequencing depth, and that the spatial increment survives depth residualization, although it was not significant in one cohort when depth was added as a covariate.
\end{enumerate}

\section{Related Work}\label{sec:related}

Reference-based integration methods such as Tangram map single-cell references onto spatial data to predict unmeasured genes \citep{Biancalani2021}, and \citet{Li2022bench} benchmarked 16 such methods. Reference-free completion fills dropout entries within a slide: Impeller learns path-based aggregations over spatial and expression graphs \citep{Duan2024}, MIST performs region-wise low-rank completion \citep{Wang2022mist}, SPRITE propagates predictions over gene and cell networks \citep{Sun2024}, and a plain spatial neighbor mean outperforms several general imputation methods \citep{Hafiz2026}. SpaCKLE completes masked entries with a transformer over a spot and its 18 nearest neighbors \citep{Mejia2024,Ruiz2025}, and SAGE-FM pretrains a graph convolutional network \citep{Kipf2017} on 416 HEST slides to reconstruct a center spot's masked genes \citep{Zhan2026}. Explanatory models such as MISTy \citep{Tanevski2022}, spatial variance component analysis \citep{Arnol2019} and NCEM \citep{Fischer2023} quantify how much of a gene's variation its spatial context explains within samples.

Evaluation practice differs widely. SpaCKLE masks entries across the center and its neighbors, SAGE-FM masks the center only with neighbors visible, and SAGE-FM splits by slide \citep{Zhan2026}; when the same gene is visible in neighbors, same-gene neighbor averages are strong baselines \citep{Wang2022mist,Hafiz2026}. Selecting features or tuning on evaluation data biases error estimates \citep{Ambroise2002,Varma2006}, graph-learning rankings change with the split \citep{Shchur2018}, and benchmarks should give baselines equal tuning effort \citep{Weber2019}. Library size is spatially structured and confounded with biology \citep{Bhuva2024}, and spot swapping blurs expression between adjacent spots \citep{Ni2022}. Well-tuned simple models often match complex ones in omics \citep{AhlmannEltze2025,Kedzierska2025,Fischer2023}, and precomputed propagation \citep{Wu2019,Frasca2020,Huang2021} matches message-passing networks \citep{Hamilton2017,Velickovic2018} on many graph benchmarks. Data thinning and molecular cross-validation estimate how much of a count signal is reproducible \citep{Batson2019,Neufeld2024}. To our knowledge, no study has measured the inflation from each leakage route in masked-gene prediction, compared neighbor-conditioned models with a closed-form multi-hop ridge regression under patient hold-out, or expressed the spatial gain against a count-based noise ceiling.

\section{Materials and Methods}\label{sec:methods}

\subsection{Data, splits and normalization}\label{sec:data}

We used four public Visium datasets. Cohort~1 (exploratory) comprises twelve formalin-fixed paraffin-embedded (FFPE) ccRCC sections (HEST INT13--INT24) from \citet{Meylan2022} (GEO GSE175540), obtained through HEST-1k \citep{Jaume2024} (case identifiers in Supplementary Table~S3), with \mbox{53\,444} spots and \mbox{17\,943} shared genes. Cohort~2 (confirmatory) comprises the twelve fresh-frozen sections of the same study (INT1--INT12); one patient was profiled in both preservations (INT24 and INT4), so 11 patients are new, and readings are also reported on these 11. The pipeline was rebuilt for cohort~2 with new folds and panels. The independent study \citep{Li2022ccrcc,LiData2022} comprises 16 fresh-frozen ccRCC sections from 8 donors (\mbox{38\,836} spots), and the prostate cohort 44 sections, one per patient (17 treatment-naive, 22 neoadjuvant-treated, 5 castration-resistant; \mbox{113\,169} spots; GEO GSE278936) \citep{Kiviaho2024}. The prostate samples were deposited with two gene annotations (\mbox{33\,538} genes for 33 samples; \mbox{36\,601} genes for 11, all neoadjuvant-treated), and we used only genes present in both.

In each ccRCC cohort the 12 cases were shuffled once (seed 42) into six folds of 8 training, 2 validation and 2 test cases, so that every case is tested once; fold files were frozen by SHA-256 hash. For the independent study, models were trained and tuned only on Meylan sections and scored once on its 16 sections; 23 of the 24 Meylan sections were used, because INT24 comes from the same patient as INT4. The prostate cohort used six patient-held-out folds stratified by treatment group. Within each fold, genes detected in at least max(10, 1\%) of training spots were ranked by training-set variance; the top 256 became inputs and the next 128 targets, so the panels are disjoint. Inputs and targets were normalized by the input-gene depth only,
\begin{equation}
X = \log\!\left(1 + 10^4 x/d\right),\qquad Y = \log\!\left(1 + 10^4 y/d\right),\label{eq:norm}
\end{equation}
where $x$ and $y$ are a spot's input and target counts and $d$ is the sum of its 256 input counts, so target counts never enter the features or the scaling. An automated audit re-checked splits, panels, features, graphs and masks in every fold (931/931 checks in cohort~1, 703/703 in cohort~2).

\subsection{Masking schemes and models}\label{sec:models}

Under the primary scheme, M3, the 128 targets are hidden in every spot at training and test time and all are scored; all conclusions use M3. Under M1, used only for context and in the leakage analysis, 30\% of the center spot's genes are hidden while neighbors stay visible. Spatial graphs connect each spot to its 6 nearest spots in the same section; molecular graphs to its 8 most similar spots by cosine distance on the inputs.

All linear models are multi-output ridge regressions \citep{Hoerl1970} solved in closed form: the per-gene training mean, expression ridge (the spot's own 256 inputs), spatial 1-hop ridge (adding the mean input profile $\bar X^{(1)}$ of the 6 neighbors) and spatial 2-hop ridge, our reference, which predicts
\begin{equation}
\hat Y_i = b + W_0^{\top} X_i + W_1^{\top} m_1 \bar X_i^{(1)} + W_2^{\top} m_2 \bar X_i^{(2)} + u\,h_i,\label{eq:ridge}
\end{equation}
with block weights $m_1, m_2$ and penalty $\alpha$ chosen on validation-case RMSE over 450 settings; $h_i$ is 1 if spot $i$ has at least one neighbor and 0 otherwise. The model has \mbox{98\,560} coefficients: for each of 128 targets, $3 \times 256$ gene weights, an intercept and the weight $u$ of $h_i$. Pre-declared controls included shuffled neighbors, a second-ring-only model, the section's mean input profile and log depth as extra blocks, an oracle giving both models each test case's true per-gene mean, two alternative normalizations, other panels, targets and graphs, and denoising controls (Supplementary Section~S1).

SIGN-MLP \citep{Frasca2020}, GraphSAGE \citep{Hamilton2017} and GAT \citep{Velickovic2018} (two layers, width 256) were trained from scratch with early stopping on validation RMSE over an 8-point grid and rerun with three seeds; a second arm started them from the 2-hop ridge solution. We re-implemented SpaCKLE \citep{Mejia2024,Ruiz2025} as described in its paper (1.28 million parameters) and the SAGE-FM network \citep{Zhan2026} as released (2.36 million) and retrained both inside our folds with their original recipe and learning-rate grids. We then gave them ridge-style z-scored inputs and other matched preprocessing; evaluated the released, pretrained SAGE-FM checkpoint (31.4 million parameters) zero-shot, calibrated and fine-tuned on the independent study; and fitted MISTy \citep{Tanevski2022} with linear and random-forest engines on the training cases of each fold, and, descriptively, within each sample as in MISTy's own use (5-fold cross-validation over spots, with 50 instead of 100 trees per forest). Implementation details and deviations are given in Supplementary Section~S1.

\subsection{Leakage ablation, noise ceiling and statistics}\label{sec:stats}

Starting from the frozen protocol, we changed one step at a time and refitted expression and 2-hop ridge: a spot-level split (S1); gene selection on all sections (G2, G3l); normalization by a depth or library that includes the targets (Nt, Nl); per-section centering or z-scoring of targets with the test section's own statistics (Nys, Nyss), against the same operation on inputs as pre-declared; visible neighbor targets (V3); and the prior models' masking schemes (M1C, M1S). A descriptive compound arm combined four of these routes: spot-level split, all-section gene selection (G2), target-including depth (Nt) and visible neighbor targets. Inflation is the safe minus the leaky RMSE per held-out case.

To estimate how much within-case variation any model could predict, each target count was split by binomial thinning into two independent halves \citep{Batson2019,Neufeld2024}. Their covariance gives the reproducible within-case variance at half depth, the ceiling $C$; models refitted on one half and scored on the other give the achieved share $A$. The share of expression ridge's reducible gap closed by spatial context is
\begin{equation}
H = (A_{\rm 2hop} - A_{\rm expr})/(C - A_{\rm expr}).\label{eq:H}
\end{equation}
We report the ceiling under a decoupled normalization, so that inputs and targets share no denominator. To ask how much of $A$ tracks depth, targets and predictions were residualized on log library size (excluding targets) and log input depth; $T = 1 - A^r/A$ is the share of achieved signal that tracks depth.

The primary metric is RMSE over all spots and targets of a test case, averaged with equal weight over cases, split exactly into a case-level offset and a within-section (centered) part,
\begin{equation}
{\rm RMSE}^2 = {\rm RMSE}_{\rm centered}^2 + {\rm RMSE}_{\rm offset}^2.\label{eq:split}
\end{equation}
The unit of inference is the held-out case, donor or patient, never the spot. Paired differences were tested with exact sign-flip tests (smallest attainable two-sided $p$: 0.00049 for 12 cases, 0.0078 for 8 donors) or Monte Carlo sign flips for 44 patients, with Holm correction \citep{Holm1979} and Benjamini--Hochberg control for gene-level tests \citep{Benjamini1995}. Decision rules were written before each real-data run; for example, a spatial gain counted as replicated only if it improved at least 9 of 12 cases with $p < 0.05$, and equivalence required a 90\% confidence interval within $\pm0.002$ RMSE \citep{Schuirmann1987}. All other analyses are labeled descriptive or post hoc. Under V3, both models, including expression ridge, additionally received the neighbors' target-gene values as two extra feature blocks (the mean over the first ring and over the second ring), with block weights chosen on validation.

\section{Results}\label{sec:results}

\subsection{Evaluation shortcuts inflate accuracy by several times the spatial effect}\label{sec:res-leak}

\begin{figure}[tbp]
\centering\includegraphics[width=\linewidth]{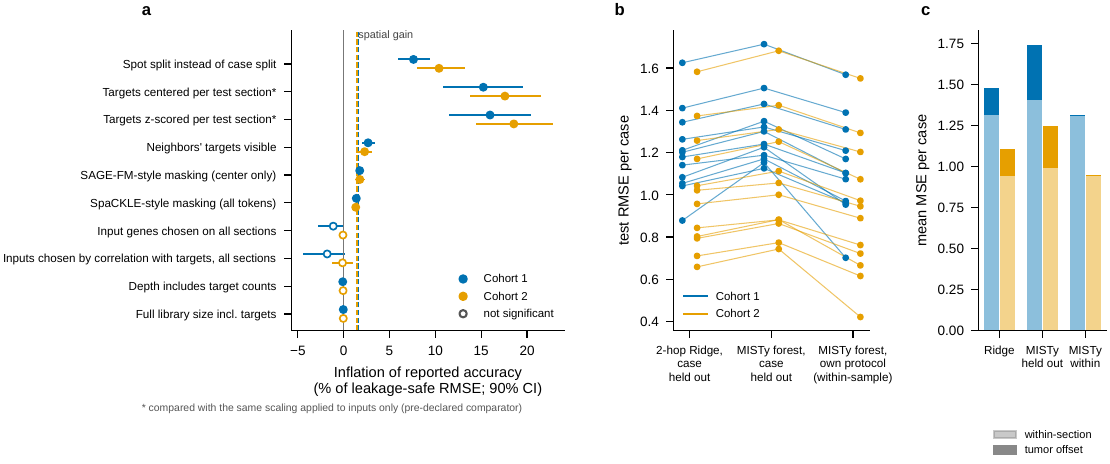}
\caption{Evaluation shortcuts inflate accuracy by several times the spatial gain. (a) Inflation of reported accuracy of 2-hop ridge per leakage route, as \% of the leakage-safe RMSE with 90\% confidence intervals over 12 held-out cases; open circles are not significant; the dashed line marks the safe spatial gain; * compared with the same scaling applied to inputs only. (b) Per-case test RMSE of 2-hop ridge, MISTy's forest under case hold-out and the same implementation run within each sample (50 instead of 100 trees). (c) Mean squared error of the conditions in (b), split into within-section and tumor-offset parts (Eq.~(\ref{eq:split})).}
\label{fig:leak}
\end{figure}

Two leakage routes dominated, and both leak the test case's own gene levels (Table~\ref{tab:leak}, Fig.~\ref{fig:leak}a). A spot-level split lowered the RMSE of 2-hop ridge by 0.092 (cohort~1) and 0.106 (cohort~2), 7.6--10.4\% of the safe error, in 12/12 cases of each cohort (Holm $p = 0.0093$, the smallest attainable over 19 arms). Scaling targets with the test section's own statistics lowered it by 15--19\% against the pre-declared comparator and by 6--11\% against the frozen protocol (post hoc). Relative to the true spatial gain (0.0197 and 0.0153 RMSE), the inflation was about 4.6 and 6.9 times as large for the spot split, 10--14 times for target scaling against the pre-declared comparator (4--7 times against the frozen protocol), 1.6 and 1.5 times for visible neighbor targets, and 0.8--1.2 times for the prior models' masking schemes (2-hop ridge, unrounded values). With four routes combined (the compound arm, Section~\ref{sec:stats}), 2-hop ridge looked 9--12\% better than the safe expression ridge, against a real gain of 1.5--1.6\%. All-section gene selection ($-0.022$ to $+0.007$) and target-including normalization ($\le 0.0014$) did not matter in this pipeline.

Leaks also distorted model comparisons. A spot split inflated a SIGN-MLP network more than 2-hop ridge (by a further 0.014 and 0.018, 12/12), shrinking the network's deficit from 0.019 and 0.030 to 0.005 and 0.012 (the network was refitted here with a single seed, so its safe deficit differs slightly from the three-seed means of 0.018 and 0.029 in Table~\ref{tab:models}). With neighbor targets visible, the ranking reversed, and a parameter-free same-gene neighbor average (1.147 and 0.945) beat every ridge model and, on the same M1 entries, SpaCKLE (1.251, 1.063) and SAGE-FM in their original settings (1.242, 1.046). Most strikingly, our random-forest implementation of MISTy, run within each sample with 5-fold spot-level cross-validation, reached 1.126 and 0.926: 14.0\% and 14.4\% better than under case hold-out and 6.4\% and 9.0\% better than 2-hop ridge, in 12/12 cases (Fig.~\ref{fig:leak}b). Its case-offset error fell from 0.562 and 0.495 to 0.024 and 0.018, while its centered error changed little (1.167 to 1.126; 0.951 to 0.926; Fig.~\ref{fig:leak}c): the within-sample split hands the model the section's own mean. Our forests fit one multi-output forest per view, a shortcut that accounts for about half of their case-held-out deficit, so their absolute levels are approximate. The two runs also differ in tree count (50 trees within samples, 100 under case hold-out). Fewer trees would be expected to lower accuracy rather than raise it, so this is unlikely to explain the improvement, but we did not rerun with matched trees and the 14\% is therefore an approximate estimate of the protocol effect. This is not a criticism of MISTy, an explanatory within-sample tool; it shows how strongly the split decides a comparison.

\begin{table}[tbp]\centering
\caption{Inflation of reported accuracy by leakage route: safe minus leaky RMSE, mean over 12 held-out cases, for expression ridge (E) and 2-hop ridge (H). All rows: 12/12 cases in both cohorts, Holm $p = 0.0093$.\label{tab:leak}}
\small\setlength{\tabcolsep}{4pt}
\begin{tabular}{@{}lccc@{}}
\toprule
Route & E, cohort 1 / 2 & H, cohort 1 / 2 & \% of safe RMSE \\
\midrule
S1 spot-level split & 0.094 / 0.107 & 0.092 / 0.106 & 7.6--10.4 \\
Nys target centering per section\textsuperscript{a} & 0.201 / 0.196 & 0.203 / 0.196 & 15--18 \\
Nyss target z-scoring per section\textsuperscript{a} & 0.211 / 0.207 & 0.214 / 0.209 & 16--19 \\
V3 neighbors' targets visible & 0.055 / 0.045 & 0.032 / 0.023 & 2.3--4.5 \\
M1C center masking (SAGE-FM style) & -- & 0.021 / 0.018 & 1.8 \\
M1S all-token masking (SpaCKLE style) & -- & 0.017 / 0.013 & 1.3--1.4 \\
\bottomrule
\end{tabular}

\smallskip
\begin{minipage}{\linewidth}\footnotesize\RaggedRight
Not inflating: all-section gene selection (G2, G3l), $-0.022$ to $+0.007$; target-including depth or library (Nt, Nl), $\le 0.0014$. The safe spatial gain (E minus H) is 0.0197 and 0.0153. \textsuperscript{a} Against the pre-declared input-side comparator; against the frozen protocol, 0.075--0.113 (6--11\%, post hoc).
\end{minipage}
\end{table}

\subsection{Under leakage-safe evaluation, spatial context gives a small, consistent gain}\label{sec:res-gain}

\begin{figure}[tbp]
\centering\includegraphics[width=\linewidth]{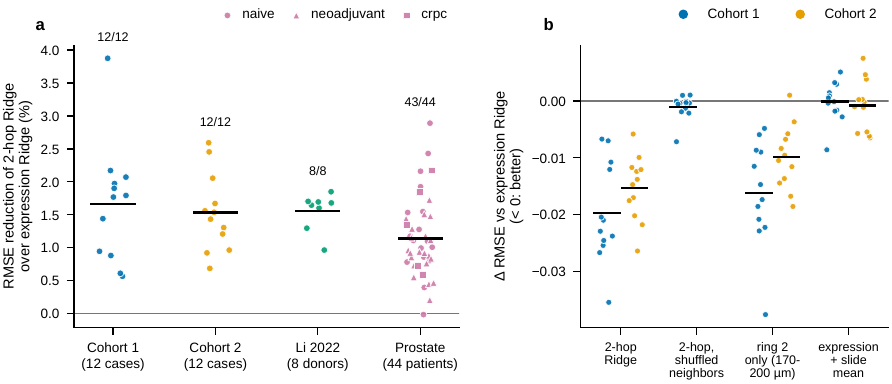}
\caption{Spatial context gives a small, consistent gain that requires real neighbors. (a) Relative RMSE reduction of 2-hop ridge over expression ridge, one dot per held-out case, donor or patient (prostate marked by treatment group), with the mean and the number improved; Li 2022 is the independent ccRCC study \citep{Li2022ccrcc}. (b) Per-case RMSE change relative to expression ridge for 2-hop ridge, 2-hop ridge with shuffled neighbors, second ring only (170--200~$\mu$m) and expression ridge plus the section's mean input profile; negative is better.}
\label{fig:gain}
\end{figure}

In cohort~1, expression ridge reached a mean case RMSE of 1.2222 (per-gene training mean 1.4203); 2-hop ridge lowered it to 1.2024, a 1.61\% reduction, in 12/12 cases (exact $p = 0.00049$). Cohort~2 reproduced every pre-declared reading: 1.0329 to 1.0176 (1.48\%) in 12/12 cases and in 11/11 new patients (Fig.~\ref{fig:gain}a). The second hop added a smaller gain ($-0.0033$, 12/12; $-0.0025$, 11/12), a third hop nothing, and molecular neighbors nothing detectable beyond spatial ones in ccRCC.

The gain requires real local neighbors (Fig.~\ref{fig:gain}b). With neighbors replaced by random spots of the same section it disappeared (1.2211 against 1.2222), and the real model beat its shuffled control in 12/12 cases. About half of the gain (46\% and 56\%) is a better prediction of each tumor's mean gene levels, yet the section's mean input profile explained only 0.6\% and 5.4\% of the gap and log depth 4.1\% and 2.8\%; 2-hop ridge beat expression ridge plus the slide mean in every case of both cohorts. Given each test tumor's true per-gene means, 2-hop ridge still won within sections (centered RMSE 1.1384 to 1.1274, 12/12; 0.9277 to 0.9211, 11/12). In absolute terms the fit is modest. The within-section $R^2$, which ignores each case's mean offset, was 0.145 and 0.119 for 2-hop ridge against 0.111 and 0.096 for expression ridge (cohorts 1 and 2; mean over genes, median over cases). Against each test case's own gene means, so that the offset counts as error, the $R^2$ of 2-hop ridge was 0.024 and $-0.291$. Neighbors 170--200~$\mu$m away alone recovered 99\% and 77\% of the 1-hop gain, which fits tissue domains spanning several spots better than RNA diffusion or spot swapping, though these are not excluded.

The gain did not depend on normalization (relative gains 1.61, 1.76 and 1.77\% in cohort~1; 1.48, 1.59 and 1.58\% in cohort~2, all 12/12), panels or graphs (Supplementary Section~S2). With 2048 training-selected inputs it was unchanged (1.50\% and 1.52\%, 12/12), but with 256 principal components of those genes it shrank to 0.48\% and 0.34\% (9/12, at the threshold). Extrapolated to zero own-input sampling noise, a positive gain remained (51\% and 79\% of the observed gain), so the gain is only partly denoising. Averaging a spot with its 8 most similar spots in expression space made it worse (2.8\% and 3.2\% higher RMSE).

\subsection{The spatial gain is broad across genes}\label{sec:res-genes}

We next asked whether the gain is confined to a few genes. Target panels are chosen within each fold, so the 12 folds of the two cohorts together contain more than 128 target genes; we tested the 166 genes that were targets in at least 8 of the 24 held-out cases. Within ccRCC sections, 124 of these 166 genes improved significantly at a false discovery rate (FDR) of 10\% and none worsened significantly; the other 42 showed no significant change in either direction. With near-constant genes excluded by a variance floor, 110 of 144 improved significantly and none worsened significantly (post hoc). The pre-declared program contrast flagged hypoxia and immune genes as depleted (Holm $p = 0.007$), but a post hoc check traced this to two near-constant genes, and with medians or a variance floor no hallmark program \citep{Liberzon2015} (hypoxia, immune, stromal, metabolic) differed (Holm $p \ge 0.89$). Spatial context therefore helps many genes a little rather than one expression program a lot.

\subsection{Neural and existing models do not beat the linear model}\label{sec:res-models}

\begin{figure}[tbp]
\centering\includegraphics[width=\linewidth]{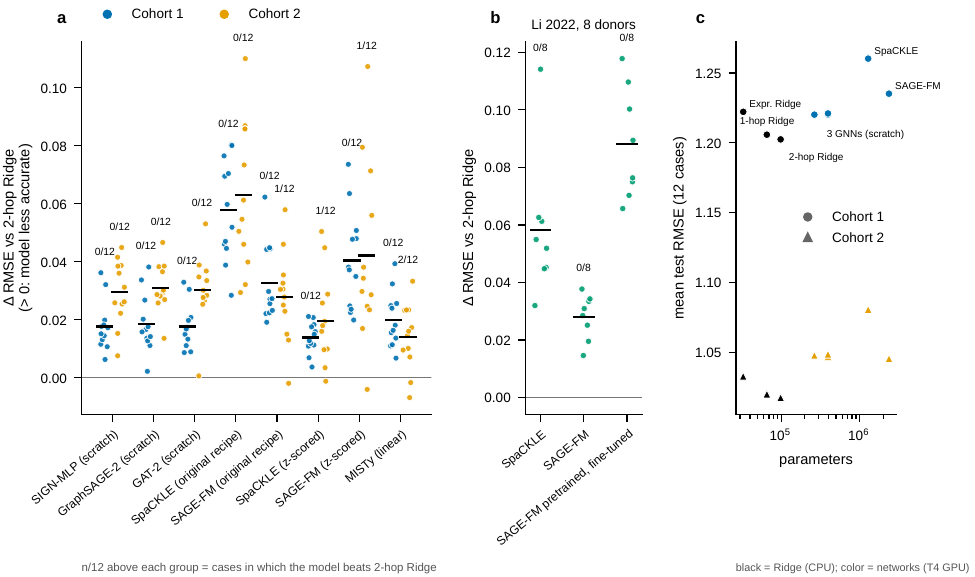}
\caption{No trained or existing neural model beats closed-form 2-hop ridge. (a) $\Delta$ RMSE (model minus 2-hop ridge) per held-out case, colored by cohort; bars are means and labels count the cases in which the model beat ridge. (b) The same on the 8 donors of the independent study, including the pretrained SAGE-FM checkpoint after fine-tuning. (c) Parameters against mean test RMSE; black markers are ridge models (CPU), colored markers networks (T4 GPU). ``Original recipe'' means that the model was retrained in our folds with its authors' training recipe, and ``z-scored'' means z-scored inputs. Li 2022 is the independent ccRCC study \citep{Li2022ccrcc}.}
\label{fig:models}
\end{figure}

Graph neural networks trained from scratch were less accurate than 2-hop ridge in every case, by about 0.018 RMSE in cohort~1 and 0.030 in cohort~2 (0/12 better, Holm $p = 0.0015$; Table~\ref{tab:models}, Fig.~\ref{fig:models}a). They overfitted rather than undertrained: no chosen run was still improving. Started from the ridge solution, they were not distinguishable from ridge (mean differences $-0.0012$ to $+0.0002$) without improving on it. Retrained SpaCKLE and SAGE-FM were worse in 24/24 and 23/24 ccRCC cases (Holm $p = 0.00098$) and in 8/8 donors of the independent study, with almost identical effect sizes (Holm $p = 0.016$). Most of SpaCKLE's excess error was case offset (82\% and 77\%). Matched preprocessing narrowed but did not close the gaps: with z-scored inputs SpaCKLE closed 68--76\% of its gap but remained worse in 23/24 cases, and SAGE-FM was no better than in its original setting; as residual learners on top of ridge, SAGE-FM learned essentially nothing and SpaCKLE was inconclusive. A ridge model limited to the same 6-configuration budget still beat z-scored SAGE-FM in at least 99.85\% of 2000 draws.

The released, pretrained SAGE-FM checkpoint did not change the ranking (post hoc, after correcting a depth conversion): zero-shot, calibrated and fine-tuned it was worse than 2-hop ridge in 8/8 donors (fine-tuned $+0.088$, Holm $p = 0.023$; Supplementary Section~S2), although it saw about \mbox{14\,000} non-target genes against ridge's 256. MISTy's linear engine was the closest competitor, worse by 0.0199 and 0.0141 (about 1.7\% and 1.4\%; 0/12 and 2/12 better), and its own views reproduced the spatial finding: its multiview model beat its intraview-only model in 24/24 cases, with about 39\% of the meta-model weight on the neighborhood views.

The reference model was also far cheaper to fit than any network (Fig.~\ref{fig:models}c): 2-hop ridge has 98\,560 parameters, fits in 0.7--2.2~s on 2 CPU cores and tunes its 450-setting grid in 62--140~s. The networks have 0.27--2.4 million parameters and, on a T4 GPU, take 9--210~s per chosen run and 69--2114~s per tuning grid. Fitting is 11--250 times cheaper, and full tuning only 1.1--1.8 times cheaper than for SIGN-MLP (Supplementary Section~S2).

\begin{table}[tbp]\centering
\caption{Neural and existing models against 2-hop ridge under M3: mean $\Delta$ RMSE (model minus ridge; positive means less accurate) and units in which the model beat ridge. Confidence intervals and $p$-values in Supplementary Table~S1.\label{tab:models}}
\small\setlength{\tabcolsep}{4pt}
\begin{tabular}{@{}lccc@{}}
\toprule
Model & Cohort 1 (12) & Cohort 2 (12) & Independent (8) \\
\midrule
SIGN-MLP, from scratch & +0.018 (0) & +0.029 (0) & -- \\
GraphSAGE-2, from scratch & +0.019 (0) & +0.031 (0) & -- \\
GAT-2, from scratch & +0.018 (0) & +0.030 (0) & -- \\
SpaCKLE, retrained & +0.058 (0) & +0.063 (0) & +0.058 (0) \\
SpaCKLE, z-scored inputs & +0.014 (0) & +0.020 (1) & -- \\
SAGE-FM, retrained & +0.033 (0) & +0.028 (1) & +0.028 (0) \\
SAGE-FM, z-scored inputs\textsuperscript{a} & +0.040 (0) & +0.042 (1) & -- \\
SAGE-FM, pretrained, fine-tuned\textsuperscript{b} & -- & -- & +0.088 (0) \\
MISTy, linear engine & +0.020 (0) & +0.014 (2) & -- \\
\bottomrule
\end{tabular}

\smallskip
\begin{minipage}{\linewidth}\footnotesize\RaggedRight
\textsuperscript{a} Chosen learning rate at the edge of the grid.\quad \textsuperscript{b} Post hoc.
\end{minipage}
\end{table}

\subsection{Most achieved signal tracks depth, but the spatial increment largely does not}\label{sec:res-ceiling}

Only a small part of within-section variation is reproducible: the median ceiling at half depth was $C = 0.153$ and 0.151 in the two cohorts and 0.160 in prostate, and spatial context closed a median 17\%, 9.5\% and 11.6\% of expression ridge's reducible gap (Eq.~(\ref{eq:H})) and part of it in all 68 cases and patients, although two pre-declared readings failed in cohort~2 (Supplementary Table~S2 and Fig.~S1). Most of what the models achieve tracks depth (median $T = 0.78$ and 0.85 for expression ridge, 0.67 and 0.77 for 2-hop ridge), but the spatial increment survived depth residualization essentially unchanged (12/12, $p = 0.0005$; 11/12, $p = 0.001$); with log depth as an explicit covariate it was not significant in cohort~2 (10/12, $p = 0.082$, driven by one atypical case, INT5), a pre-declared reading we report as not met.

\subsection{The gain transfers across studies and tissues}\label{sec:res-transfer}

Trained only on Meylan sections, 2-hop ridge lowered RMSE on the independent ccRCC study from 1.5663 to 1.5418 (1.57\%) in 8/8 donors ($p = 0.0078$, the smallest attainable), close to the 1.72\% of Meylan inner cross-validation. In prostate cancer it beat expression ridge (1.3015 to 1.2868; 1.13\%; 43/44 patients; $p < 10^{-5}$), 1-hop ridge (40/44) and shuffled neighbors (43/44), in each treatment group. Unlike in ccRCC, molecular neighbors added a small further gain (0.0009 RMSE, 38/44).

\section{Discussion}\label{sec:discussion}

When target genes never enter the features, gene selection or normalization, and whole patients are held out, spatial context improves masked-gene prediction by a small but consistent amount, on average about 1.5\% RMSE in ccRCC and 1.1\% in prostate cancer, with improvement in all or nearly all held-out units of four datasets. A closed-form 2-hop ridge regression captures it at least as well as every neural model we trained or evaluated, at a fraction of the cost. Under common shortcuts the picture changes: splitting by spot or scaling targets with the test section's own statistics inflates accuracy by several times the spatial effect, visible neighbor targets add about 1.5 times the effect, spot splitting favors the network over ridge, and leaks can reverse which model wins when neighbors' targets are visible or the split is within samples.

Three observations explain why the simple model is hard to beat. The attainable signal is small, and most of what models achieve tracks sequencing depth. The spatial signal is a local average: the second ring alone recovers most of the first ring's gain, a third hop adds nothing, and networks trained from scratch overfit. And with 8 training sections per fold, flexible models see few independent tumors from which to learn tumor-level calibration; most of SpaCKLE's excess error is exactly this offset, which input standardization largely removed. These reasons are specific to small cohorts and spot-level data, and they predict where neural models could win: many more tumors, single-cell resolution, or tasks with more reproducible signal.

Because a Visium spot averages several cells, the neighbor average describes the tissue compartment around a spot more than its touching cells: neighbors 170--200~$\mu$m away carry nearly as much information as adjacent ones, the gain is broad across genes, and expression-similar spots do not help. The gain survives depth residualization, is not a slide-level effect, and at least half of it remains when own-input sampling noise is extrapolated away. We do not claim new tumor biology.

Our results do not show that the existing models are poor: we retrained them on small cohorts in a target-hidden setting for which they were not designed, and MISTy's within-sample protocol serves its explanatory purpose. They show that a benchmark advantage is hard to interpret without patient-held-out, target-hidden evaluation and a simple multi-hop linear baseline.

\subsection{How to test spatial imputation methods, and when a linear model is enough}\label{sec:practice}

The practical value of these results is guidance for researchers who develop or choose such methods. We suggest that masked-gene studies (i) state whether the target is visible anywhere at test time, (ii) hold out patients, (iii) select genes and normalization statistics on training data only, (iv) report a ladder of simple baselines including shuffled neighbors and, where targets are visible, the same-gene neighbor mean, (v) separate tumor-level offset from within-section error, and (vi) report gains against a noise ceiling and a depth-only baseline. A method that looks better only under a spot-level split, or only while neighbors' targets are visible, has not been shown to impute unmeasured genes in new patients.

Our results also indicate when a simple linear model is enough. In every setting where we compared them, that is, spot-level ccRCC data, 8 to 19 training sections, genes hidden in all spots and prediction in new patients, no neural or existing model was more accurate than 2-hop ridge, and models trained to correct its predictions did not improve on it. In such settings we recommend 2-hop ridge as the default: it fits in seconds on a CPU, and it gives a reference that a more complex method should beat before its cost is accepted. Measuring or using more input genes helped about as much as adding neighbors (Supplementary Section~S2), so input breadth deserves attention before model complexity. A more flexible model is worth testing when there are many more patients, single-cell resolution or targets with more reproducible signal; we did not test those settings.

\subsection{Limitations}\label{sec:limitations}

Gains are small and absolute $R^2$ is low (within-section $R^2$ of 0.145 and 0.119 for 2-hop ridge, Section~\ref{sec:res-gain}), reflecting Visium noise and, once case offsets are counted, the difficulty of predicting a new patient's mean gene levels. All data are Visium at 55~$\mu$m, so findings may not transfer to single-cell platforms. The ccRCC cohorts have 12 cases each and the independent study 8 donors, which bounds attainable $p$-values; cohort~2 is a replication within the same study. Existing architectures were retrained with their recipes and limited grids, our networks had a modest tuning budget, and SAGE-FM's chosen learning rate often lay at a grid edge, so larger data or more tuning could change the ranking. The pretrained-checkpoint analysis is post hoc and covers one checkpoint and one cohort. Our MISTy forests used a multi-output shortcut, so only its linear engine supports a model comparison; the forests support only the protocol contrast, whose two runs also differ in tree count (50 against 100). The ceiling assumes Poisson sampling, and the depth-covariate test was not significant in cohort~2. In prostate, treatment group and batch are confounded for 11 patients. Histology was not analyzed. Donor sex and gender were not analyzed either; with at most 12 cases per ccRCC cohort, a sex-stratified analysis would have little power, so generalization across sexes is untested.

\section{Conclusions}\label{sec:conclusions}

When target genes are hidden everywhere and whole patients are held out, spatial context improves masked-gene prediction in Visium data by a small, consistent amount that a closed-form 2-hop ridge regression captures at least as well as graph neural networks and prior neighbor-conditioned models. The largest evaluation shortcuts inflate accuracy by several times this effect, and leaks can reverse model rankings, so claims of spatial gain should come with leakage-safe protocols, simple baselines and noise ceilings. For spot-level data from small patient cohorts, a simple linear model on neighbor averages is a sufficient default.

\section*{Supplementary material}
Supplementary Sections S1--S3, Tables S1--S3 and Fig.~S1 give implementation details, case identifiers, controls and additional results.

\section*{Data and code availability}
All data are public: HEST-1k \citep{Jaume2024}, GEO GSE175540 \citep{GEO175540} and GSE278936 \citep{GEO278936}, and the Mendeley Data deposit of \citet{Li2022ccrcc} \citep{LiData2022}. For reproducibility code is available at \url{https://github.com/sadiaruhama/MaskAudit}.

\section*{CRediT authorship contribution statement}
\textbf{Sadia Ruhama:} Conceptualization, Methodology, Software, Validation, Formal analysis, Investigation, Data curation, Visualization, Project administration, Writing -- original draft, Writing -- review and editing.

\section*{Declaration of competing interest}
The author declares no known competing financial interests or personal relationships that could have appeared to influence the work reported in this paper.

\section*{Funding}
This research did not receive any specific grant from funding agencies in the public, commercial, or not-for-profit sectors.

\section*{Acknowledgments}
The author thanks the authors of \citet{Meylan2022}, \citet{Li2022ccrcc}, \citet{Kiviaho2024}, HEST-1k, SpaCKLE, SAGE-FM and MISTy for releasing their data and code. 

\section*{Declaration of generative AI }
During the preparation of this work the author used Claude (Anthropic) in order to improve readability and language and to assist with writing, debugging, and reviewing code. After using this tool, the author reviewed and edited the content as needed and takes full responsibility for the content of the published article.

\bibliographystyle{elsarticle-harv}
\bibliography{references}

@article{Meylan2022,author={Meylan, Maxime and Petitprez, Florent and Becht, Etienne and others},title={Tertiary lymphoid structures generate and propagate anti-tumor antibody-producing plasma cells in renal cell cancer},journal={Immunity},volume={55},number={3},pages={527--541.e5},year={2022},doi={10.1016/j.immuni.2022.02.001}}

@inproceedings{Jaume2024,author={Jaume, Guillaume and Doucet, Paul and Song, Andrew H. and others},title={{HEST-1k}: a dataset for spatial transcriptomics and histology image analysis},booktitle={Advances in Neural Information Processing Systems (Datasets and Benchmarks Track)},year={2024},note={arXiv preprint arXiv:2406.16192}}

@article{Li2022ccrcc,author={Li, Ruoyan and Ferdinand, John R. and Loudon, Kevin W. and others},title={Mapping single-cell transcriptomes in the intra-tumoral and associated territories of kidney cancer},journal={Cancer Cell},volume={40},number={12},year={2022},doi={10.1016/j.ccell.2022.11.001},pages={1583--1599.e10}}

@misc{LiData2022,author={Mitchell, Thomas and Li, Ruoyan},title={Mapping single cell transcriptomes in kidney cancer [dataset]},howpublished={Mendeley Data, V1},year={2022},doi={10.17632/g67bkbnhhg.1}}

@misc{GEO175540,author={Meylan, M. and de Reyni{\`e}s, A. and Saut{\`e}s-Fridman, C. and Fridman, W. H.},title={Tertiary lymphoid structures generate and propagate anti-tumor antibody-producing plasma cells in renal cell cancer ({GSE175540}) [dataset]},howpublished={Gene Expression Omnibus},year={2022},url={https://www.ncbi.nlm.nih.gov/geo/query/acc.cgi?acc=GSE175540}}

@misc{GEO278936,author={Nykter, M. and Urbanucci, A.},title={Single cell and spatial transcriptomics highlight the interaction of club-like cells with immunosuppressive myeloid cells in prostate cancer ({GSE278936}) [dataset]},howpublished={Gene Expression Omnibus},year={2024},url={https://www.ncbi.nlm.nih.gov/geo/query/acc.cgi?acc=GSE278936}}

@article{Kiviaho2024,author={Kiviaho, Antti and Eerola, Sini K. and Kallio, Heini M. L. and others},title={Single cell and spatial transcriptomics highlight the interaction of club-like cells with immunosuppressive myeloid cells in prostate cancer},journal={Nat. Commun.},volume={15},pages={9949},year={2024},doi={10.1038/s41467-024-54364-1}}

@inproceedings{Mejia2024,author={Mejia, Gabriel and Ruiz, Daniela and C{\'a}rdenas, Paula and Manrique, Leonardo and Vega, Daniela and Arbel{\'a}ez, Pablo},title={Enhancing gene expression prediction from histology images with spatial transcriptomics completion},booktitle={Medical Image Computing and Computer Assisted Intervention -- MICCAI 2024},publisher={Springer},address={Cham},year={2024},doi={10.1007/978-3-031-72083-3_9}}

@misc{Ruiz2025,author={Ruiz, Daniela and C{\'a}rdenas, Paula and Manrique, Leonardo and Vega, Daniela and Mejia, Gabriel M. and Arbel{\'a}ez, Pablo},title={Completing spatial transcriptomics data for gene expression prediction benchmarking},year={2025},howpublished={arXiv preprint arXiv:2505.02980}}

@misc{Zhan2026,author={Zhan, X. and Xu, J. and Zheng, Y. and Good, Z. and Gevaert, O.},title={{SAGE-FM}: a lightweight and interpretable spatial transcriptomics foundation model},year={2026},howpublished={arXiv preprint arXiv:2601.15504}}

@article{Tanevski2022,author={Tanevski, Jovan and Ramirez Flores, Ricardo Omar and Gabor, Attila and Schapiro, Denis and Saez-Rodriguez, Julio},title={Explainable multiview framework for dissecting spatial relationships from highly multiplexed data},journal={Genome Biol.},volume={23},pages={97},year={2022},doi={10.1186/s13059-022-02663-5}}

@article{Duan2024,author={Duan, Ziheng and Riffle, Dylan and Li, Ren and others},title={Impeller: a path-based heterogeneous graph learning method for spatial transcriptomic data imputation},journal={Bioinformatics},volume={40},number={6},pages={btae339},year={2024},doi={10.1093/bioinformatics/btae339}}

@article{Fischer2023,author={Fischer, David S. and Schaar, Anna C. and Theis, Fabian J.},title={Modeling intercellular communication in tissues using spatial graphs of cells},journal={Nat. Biotechnol.},volume={41},number={3},pages={332--336},year={2023},doi={10.1038/s41587-022-01467-z}}

@article{Arnol2019,author={Arnol, Damien and Schapiro, Denis and Bodenmiller, Bernd and Saez-Rodriguez, Julio and Stegle, Oliver},title={Modeling cell-cell interactions from spatial molecular data with spatial variance component analysis},journal={Cell Rep.},year={2019},doi={10.1016/j.celrep.2019.08.077},volume={29},number={1},pages={202--211.e6}}

@article{Hafiz2026,author={Hafiz, F. and Azim, R. and Shatabda, Swakkhar},title={Spatial information matters: are traditional imputation methods effective for spatial transcriptomics data?},journal={Brief. Bioinform.},volume={27},number={1},pages={bbag027},year={2026},doi={10.1093/bib/bbag027}}

@article{Wang2022mist,author={Wang, Linhua and Maletic-Savatic, Mirjana and Liu, Zhandong},title={Region-specific denoising identifies spatial co-expression patterns and intra-tissue heterogeneity in spatially resolved transcriptomics data},journal={Nat. Commun.},volume={13},year={2022},doi={10.1038/s41467-022-34567-0},pages={6912}}

@article{Biancalani2021,author={Biancalani, Tommaso and Scalia, Gabriele and Buffoni, Lorenzo and others},title={Deep learning and alignment of spatially resolved single-cell transcriptomes with {Tangram}},journal={Nat. Methods},volume={18},year={2021},doi={10.1038/s41592-021-01264-7},pages={1352--1362}}

@article{Li2022bench,author={Li, Bin and others},title={Benchmarking spatial and single-cell transcriptomics integration methods for transcript distribution prediction and cell type deconvolution},journal={Nat. Methods},volume={19},pages={662--670},year={2022},doi={10.1038/s41592-022-01480-9}}

@article{Sun2024,author={Sun, Eric D. and Ma, Rong and Zou, James},title={{SPRITE}: improving spatial gene expression imputation with gene and cell networks},journal={Bioinformatics},volume={40},number={Suppl. 1},year={2024},doi={10.1093/bioinformatics/btae253},pages={i521--i528}}

@article{Ni2022,author={Ni, Zijian and Prasad, Aman and Chen, Shuyang and others},title={{SpotClean} adjusts for spot swapping in spatial transcriptomics data},journal={Nat. Commun.},volume={13},year={2022},doi={10.1038/s41467-022-30587-y},pages={2971}}

@article{Bhuva2024,author={Bhuva, Dharmesh D. and Tan, Chin Wee and Salim, Agus and others},title={Library size confounds biology in spatial transcriptomics data},journal={Genome Biol.},volume={25},pages={99},year={2024},doi={10.1186/s13059-024-03241-7}}

@inproceedings{Kipf2017,author={Kipf, Thomas N. and Welling, Max},title={Semi-supervised classification with graph convolutional networks},booktitle={International Conference on Learning Representations (ICLR)},year={2017},note={arXiv preprint arXiv:1609.02907}}

@inproceedings{Hamilton2017,author={Hamilton, William L. and Ying, Rex and Leskovec, Jure},title={Inductive representation learning on large graphs},booktitle={Advances in Neural Information Processing Systems 30},year={2017},note={arXiv preprint arXiv:1706.02216}}

@inproceedings{Velickovic2018,author={Veli{\v{c}}kovi{\'c}, Petar and Cucurull, Guillem and Casanova, Arantxa and Romero, Adriana and Li{\`o}, Pietro and Bengio, Yoshua},title={Graph attention networks},booktitle={International Conference on Learning Representations (ICLR)},year={2018},note={arXiv preprint arXiv:1710.10903}}

@inproceedings{Wu2019,author={Wu, Felix and Souza, Amauri and Zhang, Tianyi and Fifty, Christopher and Yu, Tao and Weinberger, Kilian},title={Simplifying graph convolutional networks},booktitle={Proceedings of the 36th International Conference on Machine Learning},series={PMLR},volume={97},year={2019},note={arXiv preprint arXiv:1902.07153}}

@misc{Frasca2020,author={Frasca, Fabrizio and Rossi, Emanuele and Eynard, Davide and Chamberlain, Ben and Bronstein, Michael and Monti, Federico},title={{SIGN}: scalable inception graph neural networks},year={2020},howpublished={arXiv preprint arXiv:2004.11198}}

@inproceedings{Huang2021,author={Huang, Qian and He, Horace and Singh, Abhay and Lim, Ser-Nam and Benson, Austin R.},title={Combining label propagation and simple models out-performs graph neural networks},booktitle={International Conference on Learning Representations (ICLR)},year={2021},note={arXiv preprint arXiv:2010.13993}}

@misc{Shchur2018,author={Shchur, Oleksandr and Mumme, Maximilian and Bojchevski, Aleksandar and G{\"u}nnemann, Stephan},title={Pitfalls of graph neural network evaluation},year={2018},howpublished={arXiv preprint arXiv:1811.05868}}

@article{Kapoor2023,author={Kapoor, Sayash and Narayanan, Arvind},title={Leakage and the reproducibility crisis in machine-learning-based science},journal={Patterns},volume={4},number={9},pages={100804},year={2023},doi={10.1016/j.patter.2023.100804}}

@article{Kaufman2012,author={Kaufman, Shachar and Rosset, Saharon and Perlich, Claudia and Stitelman, Ori},title={Leakage in data mining: formulation, detection, and avoidance},journal={ACM Trans. Knowl. Discov. Data},volume={6},number={4},pages={15},year={2012},doi={10.1145/2382577.2382579}}

@article{Whalen2022,author={Whalen, Sean and Schreiber, Jacob and Noble, William S. and Pollard, Katherine S.},title={Navigating the pitfalls of applying machine learning in genomics},journal={Nat. Rev. Genet.},volume={23},pages={169--181},year={2022},doi={10.1038/s41576-021-00434-9}}

@article{Varma2006,author={Varma, Sudhir and Simon, Richard},title={Bias in error estimation when using cross-validation for model selection},journal={BMC Bioinformatics},volume={7},pages={91},year={2006},doi={10.1186/1471-2105-7-91}}

@article{Ambroise2002,author={Ambroise, Christophe and McLachlan, Geoffrey J.},title={Selection bias in gene extraction on the basis of microarray gene-expression data},journal={Proc. Natl. Acad. Sci. U.S.A.},volume={99},number={10},pages={6562--6566},year={2002},doi={10.1073/pnas.102102699}}

@article{Weber2019,author={Weber, Lukas M. and Saelens, Wouter and Cannoodt, Robrecht and others},title={Essential guidelines for computational method benchmarking},journal={Genome Biol.},volume={20},pages={125},year={2019},doi={10.1186/s13059-019-1738-8}}

@article{AhlmannEltze2025,author={Ahlmann-Eltze, Constantin and Huber, Wolfgang and Anders, Simon},title={Deep-learning-based gene perturbation effect prediction does not yet outperform simple linear baselines},journal={Nat. Methods},volume={22},number={8},pages={1657--1661},year={2025},doi={10.1038/s41592-025-02772-6}}

@article{Kedzierska2025,author={Kedzierska, Kasia Z. and Crawford, Lorin and Amini, Ava P. and Lu, Alex X.},title={Zero-shot evaluation reveals limitations of single-cell foundation models},journal={Genome Biol.},year={2025},doi={10.1186/s13059-025-03574-x},volume={26},pages={101}}

@article{Neufeld2024,author={Neufeld, Anna and Dharamshi, Ameer and Gao, Lucy L. and Witten, Daniela},title={Data thinning for convolution-closed distributions},journal={J. Mach. Learn. Res.},volume={25},number={57},pages={1--35},year={2024},url={http://jmlr.org/papers/v25/23-0446.html}}

@misc{Batson2019,author={Batson, Joshua and Royer, Lo{\"i}c and Webber, James},title={Molecular cross-validation for single-cell {RNA-seq}},year={2019},howpublished={bioRxiv preprint},doi={10.1101/786269}}

@article{Hoerl1970,author={Hoerl, Arthur E. and Kennard, Robert W.},title={Ridge regression: biased estimation for nonorthogonal problems},journal={Technometrics},volume={12},number={1},pages={55--67},year={1970},doi={10.2307/1267351}}

@article{Holm1979,author={Holm, Sture},title={A simple sequentially rejective multiple test procedure},journal={Scand. J. Stat.},volume={6},number={2},pages={65--70},year={1979}}

@article{Benjamini1995,author={Benjamini, Yoav and Hochberg, Yosef},title={Controlling the false discovery rate: a practical and powerful approach to multiple testing},journal={J. R. Stat. Soc. Ser. B},volume={57},number={1},pages={289--300},year={1995},doi={10.1111/j.2517-6161.1995.tb02031.x}}

@article{Schuirmann1987,author={Schuirmann, Donald J.},title={A comparison of the two one-sided tests procedure and the power approach for assessing the equivalence of average bioavailability},journal={J. Pharmacokinet. Biopharm.},volume={15},number={6},pages={657--680},year={1987},doi={10.1007/BF01068419}}

@article{Liberzon2015,author={Liberzon, Arthur and Birger, Chet and Thorvaldsd{\'o}ttir, Helga and Ghandi, Mahmoud and Mesirov, Jill P. and Tamayo, Pablo},title={The {Molecular Signatures Database (MSigDB)} hallmark gene set collection},journal={Cell Syst.},volume={1},number={6},pages={417--425},year={2015},doi={10.1016/j.cels.2015.12.004}}

@article{Pedregosa2011,author={Pedregosa, Fabian and Varoquaux, Ga{\"e}l and Gramfort, Alexandre and others},title={Scikit-learn: machine learning in {Python}},journal={J. Mach. Learn. Res.},volume={12},pages={2825--2830},year={2011}}

@inproceedings{Paszke2019,author={Paszke, Adam and Gross, Sam and Massa, Francisco and others},title={{PyTorch}: an imperative style, high-performance deep learning library},booktitle={Advances in Neural Information Processing Systems 32},pages={8024--8035},year={2019}}

@misc{Fey2019,author={Fey, Matthias and Lenssen, Jan Eric},title={Fast graph representation learning with {PyTorch Geometric}},year={2019},howpublished={arXiv preprint arXiv:1903.02428}}

\clearpage
\setcounter{section}{0}\setcounter{equation}{0}\setcounter{table}{0}\setcounter{figure}{0}
\renewcommand{\thesection}{S\arabic{section}}
\renewcommand{\theequation}{S\arabic{equation}}
\renewcommand{\thetable}{S\arabic{table}}
\renewcommand{\thefigure}{S\arabic{figure}}
\renewcommand{\theHsection}{S\arabic{section}}
\renewcommand{\theHequation}{S\arabic{equation}}
\renewcommand{\theHtable}{S\arabic{table}}
\renewcommand{\theHfigure}{S\arabic{figure}}

\begin{center}
{\Large\bfseries Supplementary Material for: A simple neighborhood baseline is hard to beat: leakage-safe, patient-held-out evaluation of masked-gene prediction in spatial transcriptomics\par}
\end{center}

\section{Methods details}
\subsection{Controls}
Controls were defined before they were run: shuffled neighbors (input rows permuted within each section before neighbor features are computed); a second-ring-only model (neighbors at graph distance 2, 170--200~\textmu m away, first ring removed); the section's mean input profile and log depth as extra feature blocks; an oracle that gives both models each test case's true per-gene mean; two alternative normalizations (conventional, with library size minus target counts, and decoupled, with targets divided by the counts of genes that are neither inputs nor targets); panel, target-set and graph variants including 128 or 512 inputs, 128 random targets and 6- to 36-neighbor graphs; 2048 training-selected inputs and 256 principal components of them; and denoising controls that smooth a spot with its own neighbors or extrapolate the gain to zero own-input sampling noise by simulation--extrapolation (SIMEX).

\subsection{Graph neural networks}
SIGN-MLP \citep{Frasca2020}, GraphSAGE \citep{Hamilton2017} and GAT \citep{Velickovic2018}, each with two layers and width 256, were trained from scratch on the spatial graph with AdamW and early stopping on validation RMSE, over an 8-point grid of learning rate ($3\times10^{-4}$ or $10^{-3}$, no scheduler), dropout and weight decay; the chosen setting was rerun with three seeds. In a separate arm, the networks started from the 2-hop ridge solution and learned a nonlinear correction on top of it.

\subsection{Existing models}
\textbf{SpaCKLE and SAGE-FM, retrained.} We re-implemented SpaCKLE \citep{Mejia2024,Ruiz2025} as described in its paper (a two-layer transformer over a spot and its 18 nearest spots; 1.28 million parameters) and the SAGE-FM graph convolutional network \citep{Zhan2026} as released (five GCN layers over the spot and its 14 nearest spots; 2.36 million parameters). Both were retrained from scratch inside our folds, on 8 training sections per fold, or on 19 Meylan sections with 4 for validation for the independent study (23 of the 24 sections; INT24 was left out because it comes from the same patient as INT4), on the same genes, normalization and masks as the ridge models, using the original training recipes and learning-rate grids (10 rates for SpaCKLE, 4 settings for SAGE-FM), with three seeds for the chosen setting. Before the main runs, we executed the released code of both models on synthetic inputs to check our builds. When two SpaCKLE runs peaked near the end of the 10\,000-step budget, a pre-declared extension to 20\,000 steps was run.

\textbf{Matched preprocessing.} To test whether preprocessing explains the existing models' deficits, we gave each model ridge-style z-scored inputs on a 6-point grid, a distance-weighted graph for SAGE-FM, the paper's section centering and median pre-completion, and a residual arm in which the model learns a correction on top of the 2-hop ridge prediction. A ridge model restricted to the same budget of 6 randomly drawn configurations (2000 draws) was the budget-matched comparator.

\textbf{Pretrained SAGE-FM.} The released checkpoint (31.4 million parameters, pretrained on HEST-1k) was evaluated on the independent study, zero-shot, after per-gene calibration and after fine-tuning on Meylan sections. Because the checkpoint predicts raw counts from a 15-spot neighborhood mean, its outputs were converted to our depth-normalized scale using the neighborhood depth; a first conversion based on the center spot's depth was found to be wrong and the corrected analysis was run post hoc. The checkpoint's vocabulary covered 120 of 128 targets and 217 of 256 inputs.

\textbf{MISTy.} MISTy \citep{Tanevski2022} was added as the existing model whose intraview, juxtaview and paraview exclude the target gene by default, which makes it the closest existing analogue of 2-hop ridge, and because it brings a third model family. We fitted four inductive arms on the training cases of each fold: multiview and intraview-only, each with a linear engine (mistyR's linear option) and with random forests. Our implementation deviates from mistyR in four recorded ways: one multi-output forest per view instead of one forest per target, a non-negative least-squares meta-model, out-of-fold predictions from grouped training-case cross-validation, and a paraview bandwidth chosen with the linear engine. A fidelity check showed that the multi-output forest shortcut costs accuracy, so the linear engine carries the MISTy comparison. By default, mistyR also excludes the target from the juxtaview and paraview: in its \texttt{build\_model} function (\texttt{R/model.R}), the column named after the target is overwritten in every view with the spot's own target values, which then serve as the response, and the framework's model equation is likewise written for all markers except the target. In our setting the target genes are never among the inputs, so no view can contain them. We also ran MISTy within each sample with 5-fold spot-level cross-validation, as a descriptive protocol comparison. For compute reasons these within-sample forests used 50 trees, against 100 under case hold-out, and they were not rerun with matched trees.

\subsection{Leakage ablation}
Starting from the frozen protocol (S0), we changed one step at a time and refitted expression and 2-hop ridge: a spot-level split within sections (S1); gene selection on all sections, by input variance (G2) or by correlation with targets (G3l); normalization by a depth that includes the targets (Nt) or by the full library (Nl); per-section centering or z-scoring of targets with the test section's own statistics (Nys, Nyss), compared with the same operation on inputs (Nxs, Nxss), as pre-declared; neighbors' target genes made visible (V3); and SAGE-FM-style center masking and SpaCKLE-style all-token masking (M1C, M1S). A descriptive compound arm (C) combined four routes in one pipeline: the spot-level split (S1), all-section gene selection (G2), target-including depth (Nt) and visible neighbor targets (V3), with the block weights $m_1$ and $m_2$ fixed at the values chosen under S0. Its 2-hop ridge was compared with the safe expression ridge. A label-perturbation control checked that no arm could reach the test labels by another route. A SIGN-MLP tier repeated S0, S1 and V3 for a network with a single seed and a 4-point grid (its S0 deficit against 2-hop ridge, 0.019 and 0.030, therefore differs slightly from the three-seed means of 0.018 and 0.029 in Table~\ref{tab:S1}), and on the independent study we compared section-held-out with donor-held-out splits. Inflation is the safe minus the leaky RMSE per held-out case.

\subsection{Noise ceiling and depth}
To estimate how much within-case variation any model could predict, we split each target count by binomial thinning into two independent halves \citep{Batson2019,Neufeld2024}. The covariance between halves gives the reproducible share of within-case target variance at half depth, the ceiling $C$; models refitted on one half and scored on the other give the achieved share $A$. From these we derive $A/C$, the share of attainable signal captured, and
\begin{equation}
H = \frac{A_{\text{2hop}} - A_{\text{expr}}}{C - A_{\text{expr}}},\label{eq:SH}
\end{equation}
the share of expression ridge's reducible gap that spatial context closes. We report the ceiling under the decoupled normalization, so that inputs and targets no longer share a denominator, and give the shared-denominator values for comparison. To ask how much of $A$ tracks sequencing depth, we residualized targets and predictions on $[1, \log L_{\text{ex}}, \log d]$ within each case, with $L_{\text{ex}}$ the library size excluding target counts, and recomputed $C^r$, $A^r$ and $H^r$. $T = 1 - A^r/A$ is the share of the achieved signal that tracks depth, and the spatial increment survives if $A^r_{\text{2hop}} - A^r_{\text{expr}} > 0$. As a second test, both models were refitted with log depth as an explicit covariate. The ceiling assumes Poisson sampling; an overdispersion sensitivity analysis was run for the ccRCC cohorts.

\subsection{Compute profiling and software}
Parameters, fit time, full tuning time, inference time and peak memory were measured on fold 0 for every model, each on its natural device of the same Colab instance type: ridge on 2 CPU cores and networks on an NVIDIA T4 GPU. Network totals combine measured step times with logged run times from the training sessions; memory is reported per device and not ranked across devices. Analyses used Python with NumPy, SciPy, scikit-learn \citep{Pedregosa2011}, PyTorch \citep{Paszke2019} and PyTorch Geometric \citep{Fey2019}.

\section{Additional results}
\subsection{Normalization, panels, inputs and denoising}
The gain does not depend on the normalization or the panels. It held in every case of both cohorts under the conventional and decoupled normalizations, with relative size unchanged or slightly larger (cohort 1: 1.61\%, 1.76\% and 1.77\%; cohort 2: 1.48\%, 1.59\% and 1.58\%). It held with 128 or 512 inputs, moderately variable targets and 6- to 36-neighbor graphs. For 128 random target genes, mostly low-count genes with little predictable signal, it held but was small (0.36\% and 0.49\%). With 2048 training-selected inputs it was unchanged (1.50\% and 1.52\%, 12/12 in both cohorts), but with 256 principal components of those genes it shrank to 0.48\% and 0.34\% (9/12 in both, exactly at the pre-declared threshold). Input breadth is a lever as large as spatial context: 2048 genes alone matched the 256-gene spatial model, and spatial context still added on top of them.

Denoising explains part of the gain but not all of it. A separate block of neighbor averages beat smoothing the spot together with its neighbors (12/12 in both cohorts), and when the gain was extrapolated to zero own-input sampling noise by SIMEX, a positive gain remained (+0.010 and +0.012, 51\% and 79\% of the observed gain; 10/12 and 11/12 cases). At matched count budgets, however, neighbors were no substitute for a spot's own counts. Averaging a spot with its 8 most similar spots in expression space made it worse (2.8\% and 3.2\% higher RMSE), whereas spatial self-smoothing helped, so spatial neighbors supply information that expression-similar spots do not.

\subsection{Section-held-out against donor-held-out splits}
On the independent study we compared holding out sections with holding out donors. Section-held-out splits gave a lower RMSE by 0.028 for expression ridge and 0.032 for 2-hop ridge (2.1--2.5\%), in 6/6 donors with more than one section (exact $p = 0.031$, Holm $p = 0.0625$); the two splits are identical for donors with a single section. The pre-declared reading was therefore not met. With six donors, no outcome could have passed it, because the smallest attainable $p$-value after Holm correction over two models is 0.0625, so we report the difference descriptively.
\subsection{Neural and existing models}
Graph neural networks trained from scratch were less accurate than 2-hop ridge in every case: by 0.018 RMSE in cohort 1 (1.2201--1.2210 against 1.2024) and 0.029--0.031 in cohort 2 (1.0471--1.0487 against 1.0176), 0/12 cases better (Holm $p = 0.0015$ for each) (Table~\ref{tab:S1}; main-text Fig.~4a). They overfitted rather than undertrained: no chosen run was still improving, and validation error rose while training error fell. Started from the 2-hop ridge solution, the same networks were not distinguishable from ridge (mean differences between $-0.0012$ and $+0.0002$); the equivalence test was inconclusive, so they did not improve on it.

The existing architectures, retrained in the same small-data regime, were also less accurate. SpaCKLE was worse in 24/24 ccRCC cases ($\Delta = +0.058$ and $+0.063$) and SAGE-FM in 23/24 ($\Delta = +0.033$ and $+0.028$; Holm $p = 0.00098$ in each cohort). The pre-declared extension of SpaCKLE to 20\,000 steps changed its cohort-2 mean by only $+0.00003$. On the independent study, with every model trained on the same 19 Meylan sections, the result replicated with almost identical effect sizes: SpaCKLE $+0.058$ and SAGE-FM $+0.028$, worse in 8/8 donors each (Holm $p = 0.016$). Most of SpaCKLE's excess error was case offset (82\% and 77\% in the two cohorts), whereas SAGE-FM's was split roughly evenly between offset and within-section error.

Matched preprocessing narrowed but did not close these gaps. With ridge-style z-scored inputs, SpaCKLE closed 68--76\% of its gap but remained worse ($+0.014$ and $+0.020$, 23/24 cases, Holm $p = 0.0039$), and its offset share of excess error fell from about 0.8 to 0.54; SAGE-FM with z-scored inputs was no better than in its original setting ($+0.040$ and $+0.042$), and a distance-weighted graph changed little ($-0.006$, not significant). As residual learners on top of 2-hop ridge, SAGE-FM learned essentially nothing (equivalent, $|\Delta| < 10^{-4}$) and SpaCKLE was inconclusive ($|\Delta| \le 0.002$). The paper's section centering made every model worse, including ridge ($+0.128$ and $+0.099$, entirely through case offset), and median pre-completion made SpaCKLE much worse. A ridge model limited to the same budget of 6 configurations still beat z-scored SAGE-FM in at least 99.85\% of 2000 random draws and z-scored SpaCKLE in 77--91\%, so the ranking is not an artifact of ridge's larger grid.

The released, pretrained SAGE-FM checkpoint did not change the ranking (post hoc, after correcting a depth conversion). In its own protocol on unseen sections of the independent study, with raw counts and masked center entries, it imputed better than no imputation in 8/8 donors (0.2317 against 0.2958), but a same-gene average over its 14 neighbors beat it in 8/8 donors. Converted to our depth-normalized targets, it was worse than 2-hop ridge zero-shot ($+0.394$), after per-gene calibration ($+0.357$) and after fine-tuning with the loss on our scale ($+0.088$), in 8/8 donors each (Holm $p = 0.023$), and it was also worse than SAGE-FM retrained from scratch ($+0.060$ after fine-tuning). Its within-gene Pearson correlation stayed near zero ($-0.03$ against 0.31 for 2-hop ridge), because its center prediction is a function of the 15-spot neighborhood mean alone and cannot respond to the center spot's own depth or composition. The checkpoint saw about \num{14000} non-target genes under M3, against 256 for ridge, so the information asymmetry favored it.

MISTy was the closest competitor. Its linear engine was worse than 2-hop ridge by 0.0199 (cohort 1, 0/12 cases better, Holm $p = 0.0020$) and 0.0141 (cohort 2, 2/12, Holm $p = 0.0029$), about 1.7\% and 1.4\% of RMSE, the smallest deficit of any existing model in the study. Its own views reproduced the spatial finding inside an independent formulation: the multiview linear model beat its intraview-only version in 24/24 cases ($-0.0111$ and $-0.0067$, Holm $p = 0.00098$), and its meta-model gave the juxtaview and paraview about 39\% of the weight. The random-forest arms were worse still ($+0.107$ and $+0.064$), but our multi-output forest shortcut accounts for about half of that deficit, so they carry no claim.

\begin{sidewaystable}\centering
\caption{Neural and existing models against spatial 2-hop ridge under M3. Each cell: mean $\Delta$ RMSE (model minus 2-hop ridge; positive means the model is less accurate) [90\% confidence interval]; cases or donors in which the model beat ridge; Holm-corrected exact sign-flip $p$ within each comparison family. Ridge: \num{98560} parameters, fitted on CPU in 2.2~s (cohort 1, fold 0). $^{a}$Chosen learning rate at the edge of the grid. $^{b}$Implementation-limited: a multi-output forest per view, worth about half the deficit; carries no claim. $^{c}$Post hoc, after correcting the depth conversion; sees about \num{14000} non-target genes against 256 for ridge.}\label{tab:S1}
\scriptsize
\setlength{\tabcolsep}{3pt}
\resizebox{\linewidth}{!}{%
\begin{tabular}{@{}llll@{}}
\toprule
Model & Cohort 1 (12 cases) & Cohort 2 (12 cases) & Independent study (8 donors) \\
\midrule
SIGN-MLP (from scratch) & $+0.018$ [0.013, 0.022]; 0/12; 0.0015 & $+0.029$ [0.024, 0.035]; 0/12; 0.0015 & -- \\
GraphSAGE-2 (from scratch) & $+0.019$ [0.013, 0.024]; 0/12; 0.0015 & $+0.031$ [0.027, 0.035]; 0/12; 0.0015 & -- \\
GAT-2 (from scratch) & $+0.018$ [0.014, 0.022]; 0/12; 0.0015 & $+0.030$ [0.024, 0.036]; 0/12; 0.0015 & -- \\
SpaCKLE (original recipe) & $+0.058$ [0.049, 0.067]; 0/12; 0.00098 & $+0.063$ [0.050, 0.076]; 0/12; 0.00098 & $+0.058$ [0.044, 0.076]; 0/8; 0.016 \\
SpaCKLE, z-scored inputs & $+0.014$ [0.011, 0.017]; 0/12; 0.0039 & $+0.020$ [0.011, 0.028]; 1/12; 0.0039 & -- \\
SAGE-FM GCN (original recipe) & $+0.033$ [0.026, 0.040]; 0/12; 0.00098 & $+0.028$ [0.020, 0.036]; 1/12; 0.00098 & $+0.028$ [0.023, 0.033]; 0/8; 0.016 \\
SAGE-FM, z-scored inputs$^{a}$ & $+0.040$ [0.032, 0.049]; 0/12; 0.0039 & $+0.042$ [0.026, 0.058]; 1/12; 0.0039 & -- \\
SAGE-FM, pretrained, fine-tuned$^{c}$ & -- & -- & $+0.088$ [0.074, 0.101]; 0/8; 0.023 \\
MISTy, linear engine & $+0.020$ [0.015, 0.025]; 0/12; 0.002 & $+0.014$ [0.008, 0.020]; 2/12; 0.0029 & -- \\
MISTy, random forest$^{b}$ & $+0.107$ [0.079, 0.139]; 0/12; 0.002 & $+0.064$ [0.053, 0.075]; 0/12; 0.002 & -- \\
\bottomrule
\end{tabular}}
\end{sidewaystable}

\subsection{Noise ceiling}
Only a small part of within-section variation is reproducible. Under the decoupled normalization, the median ceiling at half depth was $C = 0.153$ in cohort 1 and 0.151 in cohort 2. Expression ridge's within-case error was noise-limited: its reducible share was 0.078 and 0.096. Spatial context closed a median 17\% (cohort 1) and 9.5\% (cohort 2) of expression ridge's reducible gap (Eq. (3) of the main text), and it closed part of the gap in every one of the 24 cases. The spatial increment did not shrink under decoupling (0.0120 to 0.0116 in cohort 1; 0.0066 to 0.0090 in cohort 2), so it is not an artifact of the shared denominator. Two pre-declared readings that held under the original normalization did not hold in cohort 2 under decoupling: 2-hop ridge captured at least half of the attainable signal in only 6 of 12 cases, and the median gap closed (0.095) fell just below the 0.10 threshold. Allowing for the overdispersion admissible in these data lowered $C$ by up to about a quarter and raised $H$, so the Poisson assumption makes $H$ conservative.

Most of what the models achieve tracks sequencing depth. Pooled over cases (post hoc), about 44\% of the reproducible within-case variance was linearly explained by spot depth. After residualizing targets and predictions on depth, the median share of expression ridge's achieved signal that disappeared was $T = 0.78$ (cohort 1) and 0.85 (cohort 2), and 0.67 and 0.77 for 2-hop ridge, meeting the pre-declared reading ``mostly depth''. A two-feature model of log library size and log input depth reached 62\% and 72\% of expression ridge's achieved signal. Of the depth-free reproducible signal, 2-hop ridge captured a median 33\% and 18\%. The spatial increment, in contrast, survived depth residualization essentially unchanged (12/12 cases, $p = 0.0005$; 11/12, $p = 0.001$), and the depth-free gap closed by spatial context ($H^r = 0.18$ and 0.125) was at least as large as before. With log depth as an explicit covariate in both models, the increment remained positive in 22 of 24 cases but was not significant in cohort 2 (10/12, $p = 0.082$), a result driven by one atypical case (INT5, which has the largest depth-free ceiling of all cases); we report this pre-declared reading as not met. These depth shares are upper bounds on a technical effect, since residualizing also removes biology that tracks depth, such as cell density.

\begin{figure}[tbp]\centering
\includegraphics[width=\textwidth]{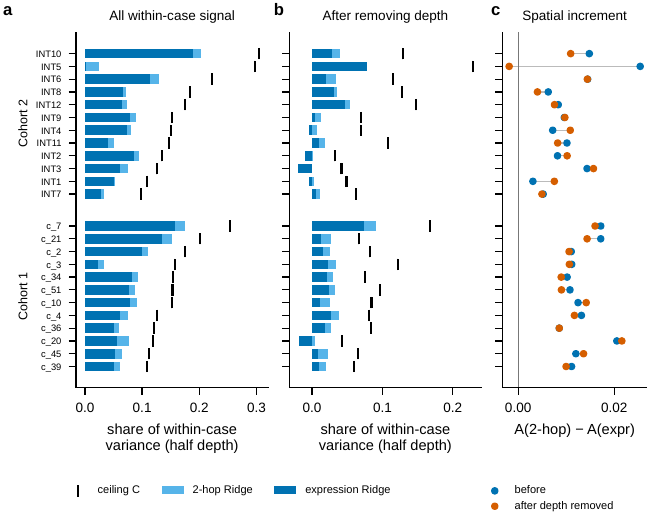}
\caption{The attainable signal is small, and most of what models capture tracks depth. Each row is a held-out ccRCC case (decoupled normalization, half depth). (a) Ceiling $C$ (tick) and the share achieved by expression and 2-hop ridge (bars). (b) The same after removing depth. (c) The spatial increment before and after depth removal. Cohort-1 cases carry the identifiers of the original study (Table~\ref{tab:ids}).}\label{fig:ceiling}
\end{figure}

In prostate cancer (descriptive for depth), the median ceiling was $C = 0.160$ and spatial context closed a median 11.6\% of expression ridge's reducible gap; across both ccRCC cohorts and prostate it closed part of the gap in all 68 cases and patients (Table~\ref{tab:ceiling}, Fig.~\ref{fig:ceiling}).

\begin{table}[tbp]\centering
\caption{Noise ceiling at half depth, median over held-out units, decoupled normalization. $T$: share of achieved signal that tracks depth (prostate descriptive).}\label{tab:ceiling}
\begin{tabular}{@{}lccc@{}}
\toprule
Quantity & Cohort 1 & Cohort 2 & Prostate \\
\midrule
Ceiling $C$ & 0.153 & 0.151 & 0.160 \\
$A$, expression / 2-hop ridge & 0.069 / 0.082 & 0.066 / 0.075 & 0.092 / 0.101 \\
$A/C$, 2-hop ridge (units $\ge 0.5$) & 0.595 (10/12) & 0.513 (6/12) & 0.601 (38/44) \\
$H$, gap closed by spatial context & 0.174 & 0.095 & 0.116 \\
$T$, expression / 2-hop ridge & 0.78 / 0.67 & 0.85 / 0.77 & 0.84 / 0.77 \\
Increment $> 0$ before / after depth removal & 12 / 12 & 12 / 11 & 44 / 44 \\
\bottomrule
\end{tabular}
\end{table}

\subsection{Transfer to other studies}
Trained only on Meylan sections, 2-hop ridge lowered RMSE on the independent ccRCC study from 1.5663 to 1.5418 (1.57\%) in 8/8 donors (exact $p = 0.0078$, the smallest attainable with 8 donors). The relative gain was almost unchanged from Meylan inner cross-validation (1.72\%) and held within sections, in all 16 sections and without the two low-depth sections. In this study the main error was within sections, not offset (offset about 7\% of the squared error), so the shift between studies raised within-section error rather than mean levels.

In prostate cancer, all three positive pre-declared readings held. 2-hop ridge beat expression ridge (1.3015 to 1.2868; 1.13\%; 43/44 patients; Monte Carlo $p < 10^{-5}$), beat 1-hop ridge (40/44) and beat its shuffled-neighbor control (43/44), and the gain held in each treatment group (naive 16/17, neoadjuvant 22/22, castration-resistant 5/5). One pre-declared null did not hold: unlike in ccRCC, adding molecular neighbors gave a small further gain (0.0009 RMSE, 0.07\%) in 38/44 patients. The prostate samples were deposited with two gene annotations: 33 samples with \num{33538} genes and 11 with \num{36601}. We used only genes present in both. The 11 samples with the second annotation are all neoadjuvant-treated, so treatment group and batch are confounded for them; on the other 33 patients every reading was unchanged. The noise-ceiling readings also held in prostate: the captured share was 0.60 (38/44 patients at least one half), the gap closed was 0.116 (patient bootstrap 0.100--0.132) and the spatial increment was positive in 44/44 patients. Across the three cohorts with a ceiling, the increment was positive in 68 of 68 held-out cases and patients.

\subsection{Gene-level results}
Target panels are chosen within each fold (128 genes per fold), so the 12 folds of the two cohorts together contain more than 128 target genes. We tested the 166 genes that were targets in at least 8 of the 24 held-out cases; 76 of them had cases in both cohorts. Within sections, 124 of the 166 genes improved significantly at a false discovery rate of 10\% and none worsened significantly; in a post hoc robustness check restricted to genes with adequate variance, 110 of 144 improved significantly and none worsened significantly. With each test tumor's true per-gene means given to both models, about half of the total gain remained ($-0.0109$, 12/12 in cohort 1; $-0.0066$, 11/12 in cohort 2). We tested whether the gain concentrated in hallmark programs \citep{Liberzon2015} for hypoxia, immune, stromal or metabolic genes. The pre-declared contrast flagged hypoxia and immune genes as depleted (Holm $p = 0.007$). A post hoc check showed that this was driven by two near-absent genes in single cases (XIST and HLA-DRB5); with a variance floor or with medians, every program contrast was close to zero (Holm $p \ge 0.89$). Several of the largest gainers were proximal tubule genes (CUBN, GATM and AQP1). CUBN was testable in cohort 2 only. This observation is post hoc and untested; it suggests that neighborhoods help most where a gene marks a spatially coherent compartment, which a pre-declared follow-up would need to test.

\subsection{Compute cost}
2-hop ridge has \num{98560} parameters (for each of 128 targets: $3 \times 256$ gene weights, one intercept and one weight for an indicator that the spot has at least one neighbor), fits in 0.7--2.2~s on 2 CPU cores and tunes its full 450-setting grid in 62--140~s. The networks have 0.27--2.4 million parameters, need a GPU, and take 9--210~s per chosen run and 69--2114~s per tuning grid on a T4. Fitting the chosen model is therefore about 11--250 times cheaper, but full tuning is only 1.1--1.8 times cheaper than for SIGN-MLP, and 15--30 times cheaper than for SpaCKLE. Network tuning was counted for one seed only, and ridge ran on a CPU against GPUs, so both biases make ridge's advantage conservative. Once trained, the networks infer faster (0.3--0.8 against 11--34~ms per 1000 spots), which is immaterial at section scale. The pretrained checkpoint has 31.4 million parameters, and the 2048-input ridge model, the most accurate variant we fitted, needs eight times the parameters and about 25 times the fit time of 2-hop ridge on 256 inputs.

\section{Case identifiers}
Cohort-1 figures use the case identifiers of the original study; Table~\ref{tab:ids} maps them to HEST section identifiers. Cohort-2 cases are labeled by HEST identifier (INT1--INT12). Patient c\_2 was profiled twice, as INT24 (FFPE, cohort 1) and INT4 (fresh-frozen, cohort 2).

\begin{table}[htbp]\centering
\caption{Cohort-1 case identifiers and HEST section identifiers.}\label{tab:ids}
\medskip
\begin{tabular}{@{}llllll@{}}
\toprule
Case & HEST & Case & HEST & Case & HEST \\
\midrule
c\_51 & INT13 & c\_34 & INT17 & c\_7 & INT21 \\
c\_45 & INT14 & c\_21 & INT18 & c\_4 & INT22 \\
c\_39 & INT15 & c\_20 & INT19 & c\_3 & INT23 \\
c\_36 & INT16 & c\_10 & INT20 & c\_2 & INT24 \\
\bottomrule
\end{tabular}
\end{table}

\end{document}